\documentclass[sigconf, nonacm]{acmart}

\usepackage{pvldb}
\renewcommand\vldbdoi{XX.XX/XXX.XX}
\renewcommand\vldbpages{XXX-XXX}
\renewcommand\vldbavailabilityurl{}

\begin{document}
\setlength{\emergencystretch}{1.5em}

\title{Regression Scout: Knowledge-Grounded, Telemetry-Gated Multi-Agent Bug Finding for a Production DBMS}

\author{Jyoti Leeka}
\affiliation{%
  \institution{Microsoft}
  \country{United States}
}
\email{leekajyoti@gmail.com}

\begin{abstract}
Large database management systems accumulate faults across query optimization,
execution, storage, recovery, and cloud-service boundaries. Synthetic testing
provides executable oracles, while production telemetry provides evidence of
customer exposure, but neither alone connects a suspicious implementation path
to a reproducible, prioritized, independently reviewed engineering change.
We present \textsc{Regression Scout}, a deployed workflow that combines
feature-specific telemetry ontologies, code knowledge graphs, incident and
retrospective knowledge, parallel bug-hunting agents, independent tester
agents, isolated DBMS reproduction, duplicate detection, and a production
evidence gate. The gate permits a defect to be rated High or Critical only
when production telemetry shows its symptom or exact trigger; a narrowly
defined exception covers code-proven security defects.

We report an observational deployment study on Microsoft SQL Server. A
snapshot of 47 runs contains 679 candidate records. Independent testers
confirmed 372 defects, 73 candidates were duplicates, and 177 were retained
below the publication threshold. The current evidence policy classifies 166
confirmed defects as filed: 127 High and 39 Critical, spanning 68 features in
seven engine areas. Of these, 145 have production telemetry evidence and 21
use the code-proven security exception. All 97 filed defects executable in an
isolated retail SQL Server environment reproduced; the remaining 69 depended
on cloud services or distributed components and were validated with
path-specific tests plus production evidence. Ninety-four percent of the
filed defects were latent, pre-existing faults rather than recent regressions.
Two case studies show how the workflow found a per-execution vector-search
memory leak and a restore-time metadata defect that crosses service and
storage-engine boundaries. We discuss the limits of agent-based validation,
telemetry as a relevance signal rather than proof of an incident, and the need
for controlled baseline experiments before attributing causal benefit to any
single component.
\end{abstract}

\maketitle

\vldbtopmatter

\section{Introduction}

Production DBMS defects are difficult to find for a structural reason: the
evidence needed to discover, prioritize, reproduce, and repair a fault is
distributed across different systems. Source code reveals implementation
paths but not fleet relevance. Specifications describe intended behavior but
become stale. Random, differential, and metamorphic testing provide powerful
oracles, but generated tests may not exercise service configurations or
long-lived state. Production telemetry shows what happened at scale, but a
signal is rarely specific enough to identify a faulty condition or a minimal
fix. Incident reports encode hard-won operational knowledge, yet usually
arrive after customer impact.

Database testing has advanced substantially from stochastic SQL generation
\cite{slutz1998rags,bati2007genetic} to optimizer-rule testing
\cite{elmongui2009transformations}, metamorphic and differential oracles
\cite{rigger2020pqs,rigger2020norec,rigger2020tlp,ba2024dqp}, continuous
fuzzing \cite{liang2024wingfuzz}, and automatic performance-regression
diagnosis \cite{jung2019apollo,liu2022amoeba}. Recent systems use LLM agents to
guide feature-level DBMS fuzzing \cite{qin2026fuzz4db}, synthesize SQL features
\cite{zhong2026shqvel}, discover semantic oracles \cite{mang2026argus}, and
reproduce community bug reports \cite{zhong2026dbugscribe}. These systems
demonstrate that agentic database testing is not itself a new contribution.
The open systems question is how to combine code, production evidence,
independent review, and engineering controls so that an autonomous search can
produce actionable changes in a large, continuously evolving DBMS.

We present \textsc{Regression Scout}, an end-to-end workflow deployed against
Microsoft SQL Server. The system first requires a feature area to have a
telemetry ontology and a verified code knowledge graph. It then partitions
the area into disjoint feature lanes and runs a fresh hunter agent per lane.
Each candidate passes through a persistent state machine: duplicate search,
fault-path analysis, production-evidence check, reproduction construction,
minimal fix, and independent tester review. A tester attempts to refute the
bug, runs the reproduction against an isolated retail build when executable,
and assesses the fix. Only then can the workflow create or retain the draft
engineering artifacts governed by policy.

The central design decision is a \emph{production relevance gate}. Ordinary
correctness and performance defects can be rated High or Critical only when
production telemetry shows the defect's symptom or exact trigger at least
once. This separates severity from plausibility: a convincing code defect
without a measurable production signal remains a useful Medium finding, but
does not consume the same operational attention as a fleet-observed defect.
A narrow security exception permits a code-proven memory corruption,
injection, authorization bypass, information disclosure, or remote-code
execution class to pass without telemetry. Raw telemetry remains private;
only aggregate counts and time windows enter shared artifacts.

This paper makes three contributions:

\begin{itemize}
  \item We describe a knowledge substrate that connects feature code,
  telemetry, specifications, workload behavior, incidents, and
  retrospectives, with freshness checks that block a hunt when the knowledge
  is older than its source.
  \item We present a reproducible multi-agent protocol for parallel feature
  hunting, independent adversarial review, isolated DBMS execution, duplicate
  prevention, telemetry-gated severity, and persistent recovery from partial
  agent failures.
  \item We report an observational deployment study over 679 candidate records
  and 166 telemetry- or security-gated filed defects, together with detailed
  case studies and explicit threats to validity.
\end{itemize}

The system name is unrelated to prior systems named SCOUT for structure-aware
prefetching \cite{tauheed2012scout} or scenario-guided unit-test generation
\cite{lee2026scout}.

\section{Problem and Design Requirements}
\label{sec:requirements}

\subsection{Why DBMS Bug Finding Needs Multiple Evidence Planes}

A production DBMS combines a monolithic engine with distributed services,
feature switches, compatibility levels, release trains, and persistent state.
A defect may be visible only when several conditions align: a query shape
selects an optimizer rule, a feature switch enables a physical operator, a
failover changes replica role, or a maintenance task revisits previously
persisted metadata. Unit tests often cover one component, while production
telemetry records a symptom after the components interact.

We model an investigation as five evidence planes:

\begin{enumerate}
  \item \textbf{Intent}: specifications, feature invariants, switches, and
  supported configurations.
  \item \textbf{Implementation}: definitions, callers, callees, data
  accesses, ownership, and recent changes.
  \item \textbf{Operation}: events, DMVs, error signals, build and train
  context, and workload distributions.
  \item \textbf{History}: incidents, retrospectives, prior fixes, recurring
  failure classes, and test escapes.
  \item \textbf{Execution}: a deterministic reproduction, build validation,
  and a fix-on/fix-off comparison.
\end{enumerate}

No single plane is authoritative. Code reachability does not prove production
use; telemetry correlation does not prove causality; a passing reproduction
does not establish fleet importance; and a prior incident is a lead rather
than evidence that the same defect has recurred.

\subsection{Requirements}

The deployment imposed six requirements.

\textbf{R1: feature-level grounding.} A hunt must start from a named DBMS
feature and its bounded code and telemetry assets, not an unconstrained
repository prompt.

\textbf{R2: broad but disjoint parallelism.} Each feature receives an
independent lane, and a lane's strategies run in a fixed order. This avoids
duplicating work while allowing up to 16 hunters to run concurrently.

\textbf{R3: evidence-gated priority.} High and Critical are operational
claims, not agent confidence scores. They require a production observation of
the defect's symptom or exact trigger, except for code-proven security classes.

\textbf{R4: independent challenge.} The agent that proposes a bug and fix
cannot be its only validator. A fresh tester must attempt to refute the bug and
assess the reproduction and fix.

\textbf{R5: executable and recoverable workflow.} Every candidate and state
transition must be persisted. The workflow must survive stopped sessions,
duplicate messages, stale workers, and interrupted reviews without silently
publishing partial work.

\textbf{R6: privacy and engineering safety.} Raw production telemetry cannot
leave its protected local store. Fixes remain draft changes without reviewers;
the system cannot merge them. Existing work owned by another engineer is
treated as a duplicate rather than adopted.

\section{System Overview}
\label{sec:overview}

\begin{figure*}[t]
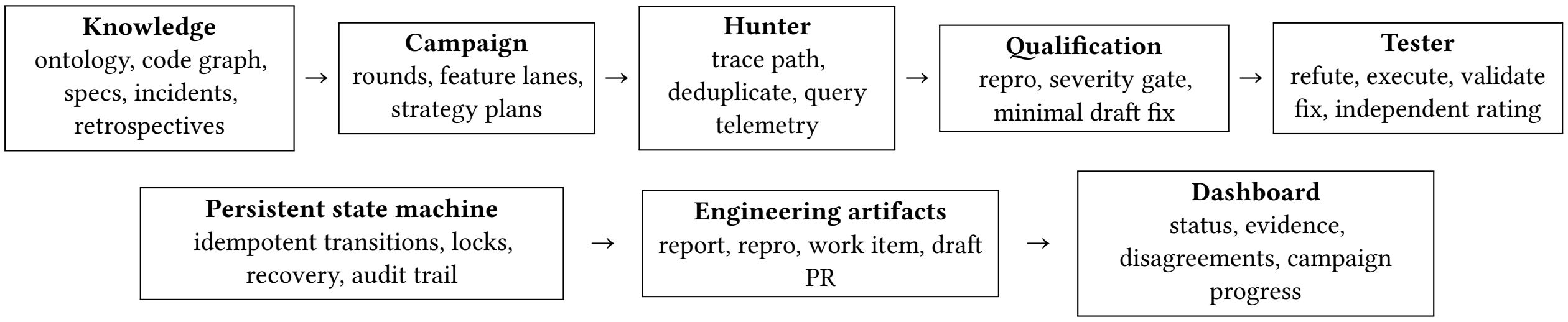

  \centering
  \small
  \setlength{\tabcolsep}{3pt}
  \begin{tabular}{c@{\hspace{0.35em}$\rightarrow$\hspace{0.35em}}c@{\hspace{0.35em}$\rightarrow$\hspace{0.35em}}c@{\hspace{0.35em}$\rightarrow$\hspace{0.35em}}c@{\hspace{0.35em}$\rightarrow$\hspace{0.35em}}c}
  \fbox{\parbox{0.16\textwidth}{\centering
    \textbf{Knowledge}\\
    ontology, code graph, specs, incidents, retrospectives}}
  &
  \fbox{\parbox{0.14\textwidth}{\centering
    \textbf{Campaign}\\
    rounds, feature lanes, strategy plans}}
  &
  \fbox{\parbox{0.14\textwidth}{\centering
    \textbf{Hunter}\\
    trace path, deduplicate, query telemetry}}
  &
  \fbox{\parbox{0.16\textwidth}{\centering
    \textbf{Qualification}\\
    repro, severity gate, minimal draft fix}}
  &
  \fbox{\parbox{0.16\textwidth}{\centering
    \textbf{Tester}\\
    refute, execute, validate fix, independent rating}}
  \end{tabular}
  \vspace{0.6em}

  \begin{tabular}{c@{\hspace{1em}$\rightarrow$\hspace{1em}}c@{\hspace{1em}$\rightarrow$\hspace{1em}}c}
  \fbox{\parbox{0.24\textwidth}{\centering
    \textbf{Persistent state machine}\\
    idempotent transitions, locks, recovery, audit trail}}
  &
  \fbox{\parbox{0.20\textwidth}{\centering
    \textbf{Engineering artifacts}\\
    report, repro, work item, draft PR}}
  &
  \fbox{\parbox{0.20\textwidth}{\centering
    \textbf{Dashboard}\\
    status, evidence, disagreements, campaign progress}}
  \end{tabular}
  \caption{The \textsc{Regression Scout} workflow. The knowledge layer bounds
  each hunt; qualification and independent testing gate engineering output.
  All transitions are persisted before agents communicate.}
  \Description{A two-row workflow diagram. The first row moves from knowledge
  through campaign planning, a hunter, qualification, and an independent
  tester. The second row shows a persistent state machine producing
  engineering artifacts and a dashboard.}
  \label{fig:architecture}
\end{figure*}

Figure~\ref{fig:architecture} shows the workflow. A user starts either a
one-off run or a campaign. A campaign driver creates rounds and an orchestrator
for each cycle. The orchestrator maps the selected area to feature lanes. Each
lane runs fresh hunters using one of four strategies:

\begin{itemize}
  \item \textbf{follow-up}: revisit incomplete fixes, suspicious prior
  changes, and open leads;
  \item \textbf{audit}: check current code against known failure classes and
  invariants;
  \item \textbf{regressions}: inspect a bounded change window for behavior
  changes;
  \item \textbf{interactions}: cross feature, switch, replica-role, and
  persistence boundaries.
\end{itemize}

A campaign may continue in rounds, pause between rounds, and resume later.
Campaign targets are never shown to hunters or testers, so a quota cannot
influence severity. A fence stops new passes when a round ends while allowing
already identified candidates to finish review.

\subsection{Persistent Candidate State}

Each candidate is a directory containing a machine-readable record and
human-readable evidence. The state machine records tester acceptance or
refutation. It distinguishes \texttt{found}, \texttt{pr\_open},
\texttt{in\_test}, \texttt{confirmed}, \texttt{rejected}, \texttt{duplicate},
\texttt{unpublished}, \texttt{disputed}, and \texttt{error}. At most two
review rounds are allowed. A tester refutation may cause the hunter to concede,
to update the fix and request re-verification, or to rebut the concern once.
After the second verdict the candidate must become final.

Transitions are lock-protected and idempotent. A repeated verdict is a no-op;
a late message cannot move a candidate backward; and a verdict for the wrong
round is rejected. This design matters because the agents and their tools are
not transactional. Persistent protocol state converts asynchronous,
occasionally duplicated messages into a deterministic engineering record.

\subsection{Engineering Boundaries}

Hunters do not modify a developer checkout. They read an indexed repository
or a read-only mirror, materialize only the files needed for a fix, and create
a draft branch through service APIs. Testers execute SQL Server from an
isolated copy of retail build outputs, never from the source checkout. A draft
change must include a duplicate-search record and either executable SQL or a
documented explanation of why the path cannot be reached in a standalone
engine. The workflow rejects zero-byte changed files, missing required
description sections, and non-draft publication.

\section{Knowledge Substrate}
\label{sec:knowledge}

\subsection{Telemetry Ontologies}

A telemetry ontology maps a feature to:

\begin{itemize}
  \item code anchors and feature switches;
  \item events, DMVs, operational tables, and error signatures;
  \item trigger conditions and expected state transitions;
  \item evidence queries and positive controls;
  \item known data-quality traps and privacy constraints; and
  \item failure modes that connect signals to code.
\end{itemize}

The ontology's purpose is not to encode a complete DBMS model. It narrows the
search and prevents invalid telemetry shortcuts. For example, a zero result is
not evidence of absence when the queried cluster does not contain the table,
the positive control is empty, or a partial query failure occurred. Evidence
queries therefore summarize full windows and record cluster-level failures
separately.

\subsection{Code Knowledge Graphs}

A code knowledge graph contains resolved definitions and relationships for a
feature: calls, data accesses, ownership, instantiation, type relations, and
source spans. It adds feature-specific invariants and bug-pattern hunts such as
missing release paths, asymmetric role gating, stale persisted state, integer
underflow, lifetime mismatches, and error-path retries.

The graph complements, but does not replace, source inspection. Static edges
do not prove runtime dispatch or production reachability. A hunter cites the
source revision and reads the relevant implementation before claiming a
defect.

\subsection{History and Workload Knowledge}

The knowledge layer also contains incident and retrospective ontologies. A
retrospective records the release train where a regression appeared, its
repair or mitigation train, root-cause class, and why existing testing or
telemetry missed it. These records seed audits for recurring failure classes.
They are never themselves telemetry evidence for a new bug.

Feature workload models classify production query profiles into OLTP, OLAP,
mixed/HTAP, batch/ETL, and ad hoc categories, then relate code-level
optimizations to the workloads where they engage. Hunters use these models to
select realistic configurations and query shapes, not to infer correctness.

\subsection{Freshness and Local Overlays}

Knowledge can become dangerous when stale. Before a hunt, the system compares
the source revisions recorded by an ontology and graph with the current source
checkout, rechecks cited or scoped files, and verifies the graph's integrity
record. If source is newer, a knowledge-builder agent creates a versioned local
overlay and reruns verification. If the source checkout is older than the
knowledge asset, the system reports \emph{source-behind} and refuses to rebuild
newer knowledge from older code. Later runs prefer the newest verified overlay.

At the evaluation snapshot, 11 configured areas exposed 112 feature lanes.
The deployment required each area to name at least one ontology and one
verified graph before a campaign could start.

\section{Candidate Qualification}
\label{sec:qualification}

\subsection{Duplicate Prevention}

Before creating a change, the hunter searches active and draft pull requests,
work items, earlier system findings, and recent source history. A candidate is
a duplicate when the same defect, trigger, or symptom is already tracked or
fixed. The system also refuses to create work for an open issue created by
another party and assigned to someone else. Duplicate records remain in the
evaluation corpus because they measure search overlap and prevent repeated
engineering cost.

\subsection{Production Evidence Gate}

The system separates \emph{severity} from \emph{confidence}. Confidence
describes the strength of the code trace. Severity describes customer and
service impact and is constrained by production evidence.

For ordinary defects, High or Critical requires production telemetry showing
the defect's symptom or exact trigger at least once. One server and one
database are sufficient; rarity does not lower severity. Feature usage alone
is insufficient. A positive control must establish that the telemetry source
was active in the same window. If the relevant signal is absent or unavailable,
the maximum severity is Medium.

Critical additionally requires a critical effect such as wrong results, data
loss, corruption, crash, or a traced path to an escalated symptom class with
incident or operational-runbook history. The tester may re-run telemetry
queries, but the hunter's recorded evidence determines whether the gate is
open. This avoids making severity depend on whether a second agent happens to
repeat a costly fleet query.

The security exception is deliberately narrow. A newly identified,
code-proven defect in a specified security class may be High or Critical
without a production event. The report names the missing check and reachability
argument, not an exploit procedure.

\subsection{Reproduction}

Every publishable candidate has an SSMS-executable SQL script when the defect
is reachable in a standalone engine. The tester launches a fresh, isolated
instance from a retail build, executes the hunter's script and an independently
constructed script, and records one of four outcomes: reproduced, not
reproduced, not executable, or not executed. The fix is evaluated on a build
containing the proposed change, preferably with switch-on and switch-off runs.

Some cloud-service and distributed-storage paths cannot execute in a local SQL
Server process. Those candidates require the closest path-specific test (for
example, a unit test with a storage mock or a deterministic model of a
serialization boundary), an explicit \texttt{NOT REPRODUCIBLE} statement for
SSMS, and production evidence of the exact trigger or symptom.

\subsection{Independent Tester}

The tester receives the candidate after a draft fix exists. It re-derives the
fault path, searches for design intent, executes the reproduction when
possible, probes alternatives, and evaluates whether the fix is complete and
safe. Its verdict includes separate bug, fix, severity, telemetry, and
reproduction judgments. The hunter remains responsible for the final
decision, but cannot skip the tester for a filed candidate.

This is adversarial redundancy, not a formal oracle. Both agents may share the
same model family and repository context, so their errors are not independent
in the statistical sense. The protocol nevertheless creates a second
investigation trace and exposes disagreements for human review.

\subsection{Privacy}

Raw telemetry may include server, database, subscription, tenant, application,
query, and message identifiers. It remains in protected local candidate
folders. Reports and dashboards retain only aggregate counts, time windows,
tables, events, and filters. When evidence is synchronized to engineering
artifacts, identifier-like values and free text are redacted; a query whose
text names a customer is withheld entirely.

\section{Evaluation}
\label{sec:evaluation}

\subsection{Research Questions}

We evaluate the deployed system with four questions:

\begin{description}
  \item[RQ1:] What candidate and confirmed-defect yield did the workflow
  produce across DBMS areas?
  \item[RQ2:] How often did the duplicate, telemetry, severity, and
  reproduction gates change the engineering outcome?
  \item[RQ3:] Can the workflow validate defects that cross local engine and
  cloud-service boundaries?
  \item[RQ4:] What claims remain unsupported without controlled baselines?
\end{description}

\subsection{Dataset and Method}

We extracted a frozen aggregate snapshot generated on
2026-12-22 10:13:55 UTC from the system dashboard and run directories. The
snapshot contains 679 candidate records from 47 runs that produced at least
one candidate. It covers seven areas with filed defects: Intelligent Query
Processing (IQP), Query Store (QDS), plan cache, Hyperscale query and storage
services, Hyperscale log services, and recovery/in-memory processing.

The dashboard derives status from persistent candidate records rather than
agent summaries. We count a defect as \emph{confirmed} only after the tester
confirmed it and the hunter accepted the verdict. We count a defect as
\emph{filed} only when it is confirmed, rated High or Critical, and has either
qualifying production telemetry or the code-proven security exception. This
definition is stricter than ``has a draft PR'': publication thresholds evolved
during deployment, so older Medium and Low defects may have historic draft
changes even though they are not filed under the current policy.

We use only aggregate metadata. We do not inspect or export customer
identifiers, raw query text, or raw telemetry rows. The extraction script and
the aggregate JSON used for this paper are included with the draft.

\begin{table}[t]
  \caption{Evaluation snapshot. Percentages use all 679 candidates unless
  stated otherwise.}
  \label{tab:summary}
  \centering
  \begin{tabular}{lr}
    \toprule
    Metric & Count \\
    \midrule
    Candidate records & 679 \\
    Runs with candidates & 47 \\
    Confirmed defects & 372 (54.8\%) \\
    Duplicate candidates & 73 (10.8\%) \\
    Unpublished below threshold & 177 (26.1\%) \\
    Historic draft PR records & 400 \\
    Filed High/Critical defects & 166 (24.4\%) \\
    \quad High & 127 \\
    \quad Critical & 39 \\
    Filed with production telemetry & 145 \\
    Filed via security exception & 21 \\
    Executable and reproduced & 97 \\
    Not executable in local engine & 69 \\
    \bottomrule
  \end{tabular}
\end{table}

\subsection{RQ1: Yield and Breadth}

Table~\ref{tab:summary} summarizes the snapshot. Testers confirmed 372 defects,
or 54.8\% of all candidate records. Of the full candidate set, 73 were
duplicates and 177 were preserved as unpublished findings below the current
High publication threshold. The current gate yields 166 filed defects: 127
High and 39 Critical. All 166 have a confirming tester verdict.

The filed defects span 68 distinct feature identifiers in seven areas
(Table~\ref{tab:areas}). IQP accounts for 99 filed defects because it was the
earliest and longest-running campaign. The later cloud-service campaigns show
a different validation profile: many defects depend on page servers,
management services, remote storage, or distributed redo and therefore cannot
execute in a standalone engine.

\begin{table*}[t]
  \caption{Filed defects by area. ``Reproduced'' means the isolated retail
  SQL Server execution reproduced the defect. ``Not executable'' means the
  required distributed or service component was absent; these candidates used
  path-specific tests and production evidence.}
  \label{tab:areas}
  \centering
  \begin{tabular}{lrrrrrr}
    \toprule
    Area & Filed & Critical & High & Features & Reproduced & Not executable \\
    \midrule
    Intelligent Query Processing (IQP) & 99 & 31 & 68 & 27 & 84 & 15 \\
    Hyperscale query/services (SOCRATES) & 20 & 0 & 20 & 12 & 0 & 20 \\
    Hyperscale log service (HSLOG) & 16 & 0 & 16 & 9 & 0 & 16 \\
    Hyperscale storage (HSSTORE) & 12 & 2 & 10 & 7 & 1 & 11 \\
    Recovery and in-memory (ADRXTP) & 11 & 1 & 10 & 7 & 4 & 7 \\
    Query Store (QDS) & 7 & 4 & 3 & 5 & 7 & 0 \\
    Plan cache & 1 & 1 & 0 & 1 & 1 & 0 \\
    \midrule
    Total & 166 & 39 & 127 & 68 & 97 & 69 \\
    \bottomrule
  \end{tabular}
\end{table*}

Only 10 filed defects were classified as recent regressions; 156 (94.0\%)
were pre-existing latent faults. This result suggests that a change-window
regression detector alone would miss most of the actionable output. The
feature audit, interaction, and historical follow-up strategies were therefore
essential to coverage, although our observational data cannot isolate their
individual causal contributions.

\subsection{RQ2: Effect of Engineering Gates}

\textbf{Duplicate gate.} The system stopped 73 candidates as duplicates,
10.8\% of the corpus. This count includes overlap with earlier system findings,
active or draft changes, work items, and already-fixed source history. It
measures avoided duplicate engineering work, not detector false positives.

\textbf{Telemetry gate.} Of 372 confirmed defects, 196 (52.7\%) lacked
qualifying production evidence at the snapshot: their evidence was absent,
the signal did not exist, or the feature-specific query found no match. These
defects could not be High or Critical under the current policy. Ten additional
confirmed defects had a qualifying signal but remained Medium because their
impact did not meet the High definition. Among filed defects, 145 passed with
production telemetry and 21 with the security exception.

\textbf{Publication threshold.} The workflow retained 177 candidates as
\texttt{unpublished}: they keep their report, duplicate check, telemetry
attempt, and reproduction, but create no new draft fix, tester, or work item
under the current High-only policy. Retention permits a later telemetry
observation to raise a finding without rediscovering it.

\textbf{Tester gate.} Across the complete snapshot, testers emitted 388 bug
verdicts: 382 confirmed and six refuted. A refuted verdict is not necessarily a
final rejection because the two-round protocol permits a corrected fix or a
bounded rebuttal. The final state contains 372 confirmed and four rejected
candidates, with the remainder either non-published, duplicate, in progress,
or failed for tooling reasons. In a separate focused vector-feature follow-up,
fresh testers refuted five of 17 low-bar candidates as by design, externally
caused, or having no observable effect.

\textbf{Reproduction gate.} All 97 filed defects executable in the isolated
retail engine reproduced (97/97). The other 69 were explicitly not executable
in that environment. We do not count a path-specific unit test or production
signal as an SSMS reproduction. This distinction prevents a success-shaped
fallback for distributed defects.

\subsection{RQ3: Case Studies}

\subsubsection{Vector Search Memory Lifetime}

A vector-query hunt first refreshed three stale feature assets, then split the
feature into six disjoint lanes covering binding, ANN search operators,
distinct flow, pruning, and DML maintenance. One lane traced an ownership
mismatch: both a vector hash-flow-distinct operator and the ANN primary
allocated per-execution memory-accounting state but failed to release it.

The production query matched the exact trigger in 512 sampled executions
across 13 servers and 14 databases over seven days. The isolated retail build
retained approximately 4,096 bytes per execution in the relevant memory
object; a stress run retained 6,160,384 bytes. The minimal fix added the
missing release at both ownership sites. On the fixed build, the same plan and
workload retained zero bytes. Component and xcopy builds completed without
errors.

The same hunt found a real, reproducible vector-index maintenance defect, but
the production query found no evidence of its exact trigger or symptom. The
gate therefore capped it at Medium rather than treating local reproducibility
as fleet priority. This illustrates the intended separation between
correctness evidence and operational severity.

\subsubsection{Restore-Time Storage Metadata}

A storage-service lane found a cross-component serialization defect. During
restore and storage-account migration, a management-service writer rewrote a
UTF-16 JSON metadata blob and padded it to a 512-byte boundary. When the JSON
length was already an exact multiple of 512, the writer added no zero bytes and
therefore no terminating null character. The engine-side reader parsed until
the first null character, so the defect appeared nondeterministically when
slack bytes happened not to be zero.

Production evidence contained 81 matching parse failures on 13 servers and 55
metadata blobs. The standalone SQL Server environment could not execute the
management service, remote object store, and page server. The tester therefore
recorded the SSMS reproduction as not executable, built a path-specific unit
test around the storage-client abstraction, and independently modeled the
padding for 300 lengths. The model showed the unfixed exact-boundary case
ending in the final JSON character and the fixed case reserving a null
character, while all other lengths remained byte-identical.

The case demonstrates why a DBMS bug-finding system must not equate ``not
locally executable'' with ``unvalidated.'' It also shows the opposite risk:
telemetry alone would identify parser failures but not the service-side writer
that created the malformed state.

\subsection{RQ4: What the Deployment Does Not Establish}

The study is observational. It has no matched-budget comparison against a
single agent, a conventional fuzzing system, or variants with the ontology,
graph, telemetry gate, or tester removed. The counts therefore establish
deployment output, not the marginal contribution of each component.

The corpus is also policy-shaped. A candidate exists only if a hunter recorded
it, and a filed defect exists only after the system's gates. Historic
publication thresholds changed during deployment. A tester is another LLM
agent rather than a human maintainer, and shared model behavior can correlate
their errors. Finally, draft engineering artifacts do not imply that fixes
were reviewed, merged, or released.

A controlled evaluation should run matched feature lanes with equal tool and
token budgets, compare against APOLLO-style generation, SQLancer oracles, and
a single-agent repair baseline, and measure unique maintainer-confirmed
defects, false positives, missed known defects, time to executable
reproduction, and fix acceptance.

\section{Related Work}
\label{sec:related}

\subsection{DBMS Testing and Oracles}

RAGS established massive stochastic SQL testing in a SQL Server context
\cite{slutz1998rags}; genetic and feedback-directed generation later targeted
feature coverage \cite{bati2007genetic}. Rule-directed testing exercises
optimizer transformations and their interactions \cite{elmongui2009transformations}.
PQS, NoREC, and TLP provide strong correctness oracles through pivot rows,
non-optimizing rewrites, and query partitioning
\cite{rigger2020pqs,rigger2020norec,rigger2020tlp}. Query-plan guidance and
differential query plans expand plan coverage and compare the same query under
different plans \cite{ba2023qpg,ba2024dqp}. These methods provide complementary
oracles. \textsc{Regression Scout} instead organizes feature knowledge,
production relevance, reproduction, and engineering validation around
candidates; it can use generated tests but does not replace semantic oracles.

\subsection{Performance Regression and Continuous Testing}

APOLLO generates performance-regression queries, minimizes them, bisects
commits, and applies statistical debugging \cite{jung2019apollo}. AMOEBA uses
equivalent queries as a performance oracle \cite{liu2022amoeba}. WingFuzz
addresses continuous DBMS fuzzing under evolving source, specifications, and
noisy anomaly assessment \cite{liang2024wingfuzz}. Production index tuning
validates recommendations against live behavior and automatically reverts
regressions \cite{das2019autoindex}. Our work differs in its target: unknown
implementation defects across many DBMS components rather than one query
generator, performance oracle, or tuning action. The systems are natural
baselines for controlled follow-up experiments.

\subsection{Agentic Database Testing and Diagnosis}

Fuzz4DB uses LLM agents to analyze feature changes and guide delta fuzzing
\cite{qin2026fuzz4db}; ShQveL synthesizes SQL features for existing generators
\cite{zhong2026shqvel}; Argus discovers solver-checked database test oracles
\cite{mang2026argus}; and DBugScribe reconstructs executable scenarios from
community reports \cite{zhong2026dbugscribe}. These papers preclude claims that
feature-guided, LLM-assisted, or reproduction-oriented DBMS testing is novel
in isolation.

D-Bot and DBAIOps combine database knowledge, tools, graphs, and LLM reasoning
for operational diagnosis \cite{zhou2024dbot,zhou2026dbaiops}. iSQUAD diagnoses
intermittent slow queries from production signals \cite{ma2020isquad}, while
Panda grounds performance-debugging recommendations
\cite{singh2024panda}. \textsc{Regression Scout} targets proactive discovery
and repair of previously unknown engine defects rather than diagnosis of a
reported operational anomaly.

\subsection{Software Agents, Code Graphs, and Incident Knowledge}

AutoCodeRover uses program structure for autonomous improvement
\cite{zhang2024autocoderover}; Agentless shows that a simple
localize--repair--validate pipeline can rival more elaborate agents
\cite{xia2025agentless}; and RepoGraph demonstrates repository-level graph
guidance \cite{ouyang2025repograph}. These results motivate our use of resolved
code relationships but also require us to justify orchestration through
measured workflow outcomes rather than agent count.

Incident-derived knowledge graphs have been mined from cloud investigations
\cite{saha2022rootcause,shetty2022softner}. We use incident and retrospective
knowledge as bounded leads and severity context, never as proof that a new
defect is present. This distinction is important because historical
similarity can otherwise amplify confirmation bias.

\section{Ethics, Privacy, and Artifact Availability}

The system analyzes proprietary source code and protected production
telemetry. The evaluation reports only aggregate counts and synthetic or
structure-only examples; it contains no customer identifiers, raw queries,
messages, or server and database names. Security findings are summarized only
by workflow class and aggregate count, without exploit procedures.

The complete deployment cannot be made public because it contains proprietary
DBMS code, internal engineering records, and access-controlled telemetry.
The draft artifact contains the official PVLDB template, paper source,
bibliography, an aggregate evaluation JSON, and a deterministic extraction
script that recomputes every table from an authorized local dashboard
snapshot. A submission must place the releasable subset in a public archival
repository or provide the required availability exception and reviewer access
through the venue process.

\section{Conclusion}

\textsc{Regression Scout} treats production DBMS bug finding as an evidence
integration and workflow-control problem. Feature ontologies and code graphs
bound the search; parallel hunters investigate disjoint lanes; duplicate,
telemetry, severity, and reproduction gates constrain publication; and fresh
tester agents challenge each filed defect. In an observational SQL Server
deployment, the workflow recorded 679 candidates, confirmed 372 defects, and
filed 166 High or Critical defects across 68 features. All 97 locally
executable filed defects reproduced, while 69 distributed defects were
explicitly marked not executable and validated through other evidence.

The deployment demonstrates that an agentic workflow can produce substantial,
auditable engineering output when its authority is limited by deterministic
state transitions and evidence gates. It does not yet establish that the
multi-agent design outperforms matched conventional or single-agent baselines.
That controlled comparison, together with maintainer acceptance and released
fix outcomes, is the next empirical step.

\bibliographystyle{ACM-Reference-Format}
\bibliography{references}

\end{document}